\pdfoutput=1
\documentclass[11pt]{article}
\newcommand{\method}{CellCodex}
\newcommand{\shorttitle}{\method: An LLM-Based Virtual Cell for Genetic and Pharmacological Perturbations}
\usepackage{arxiv_preprint}

\title{\method: An LLM-Based Virtual Cell\\for Genetic and Pharmacological Perturbations}

\author{
  \textbf{Mutian Hong} \\[0.4em]
  \small School of Engineering, Westlake University, Hangzhou, Zhejiang 310030, China \\[0.35em]
  \small Code \& Data: \url{https://github.com/Ori-Replication/cellcodex}
}
\date{December 2026}

\begin{document}
\maketitle

\begin{abstract}
Predicting how genetic knockdowns and small-molecule drugs remodel cellular transcription is a central challenge for virtual cell modeling. Existing expression-space models rely on measured baseline expression profiles ($\mu_0$) for each query cell line, limiting their use on unprofiled lineages and often blurring gene-level specificity on unseen targets. Frontier large language models (LLMs) possess extensive biological world knowledge and offer strong potential for cellular perturbation reasoning. However, directly prompting an LLM still yields low whole-transcriptome differential expression accuracy. Here we present \method, a training-free virtual cell built on a frozen LLM that predicts directional differential expression for genetic and chemical perturbations without task-specific parameter training or baseline profiles for unseen cell lines. Offline, \method\ organizes training perturbation screens into a quantitative experimental database and compiles a hierarchical reference handbook through iterative prediction--error reflection on training screens followed by full-corpus synthesis across molecular pathways, assay platforms, and training cell lines. At inference time, frozen GPT-6.3-Astra queries both resources over up to three rounds of tool use and directly outputs ranked upregulated and downregulated gene lists. Across 960 held-out perturbations spanning 560 CRISPRi knockdowns and 400 Tahoe-100M drug treatments, \method\ increases directional F1 by 2.45-fold over direct LLM prompting on genetics (16.53 vs.\ 6.76) and 17.6-fold on drugs (27.53 vs.\ 1.57). It ranks first on all twelve genetic metrics against nine task-specific baselines, achieves the highest within-cell-line discrimination on held-out compounds (0.610) while outperforming all neural and bio-embedding baselines in directional F1 on seven of eight training cancer lines, and autonomously selects biologically homologous training cell lines when predicting unprofiled lineages.
\end{abstract}

\section{Introduction}

Understanding how genetic perturbations and small-molecule compounds reshape the human transcriptome is foundational to functional genomics and drug discovery~\citep{bunne2024how}. Large-scale single-cell Perturb-seq and chemical screening atlases now profile thousands of CRISPR interference knockdowns and drug treatments across human cell lines~\citep{replogle2022mapping,nadig2025transcriptome,huang2025xatlas,zhang2025tahoe}. Building a reliable virtual cell from these atlases requires recovering target-specific effector genes with the correct regulatory sign, calibrating response breadth across three orders of magnitude from focal lesions affecting a dozen genes to core cellular machinery shifting thousands of transcripts, and generalizing to previously unseen perturbations and cell lineages~\citep{ahlmann2025deep,vinas2025systema}.

Existing methods follow two main approaches, each with distinct limitations. Expression-space parametric models, including latent generative architectures~\citep{lopez2018deep,lotfollahi2023cpa,hetzel2022chemcpa}, knowledge-graph networks~\citep{roohani2024predicting,wenkel2026txpert}, set transformers~\citep{adduri2025state}, and Perceiver-IO aggregators~\citep{verma2026pie}, learn continuous mappings from measured baseline expression and perturbation descriptors to transcriptional shifts. Although effective when transferring familiar perturbations across profiled lines, these models depend on baseline profiling for every evaluated cell line and frequently lose rare-gene specificity and perturbation discrimination on unseen targets. A second approach leverages the extensive biological world knowledge of frontier LLMs for cellular reasoning~\citep{levine2024cell2sentence,wu2025perturbqa,zhang2025cellverse,wei2025vcworld,fang2025cello1,hong2026ripple}. Yet without quantitative experimental grounding, direct prompting falls short on full-transcriptome differential expression: directly prompting GPT-6.3-Astra on our genetic and chemical benchmarks reaches only 6.76 directional F1 on genetic screens and 1.57 on drug screens.

\begin{figure*}[t]
    \centering
    \includegraphics[width=\textwidth]{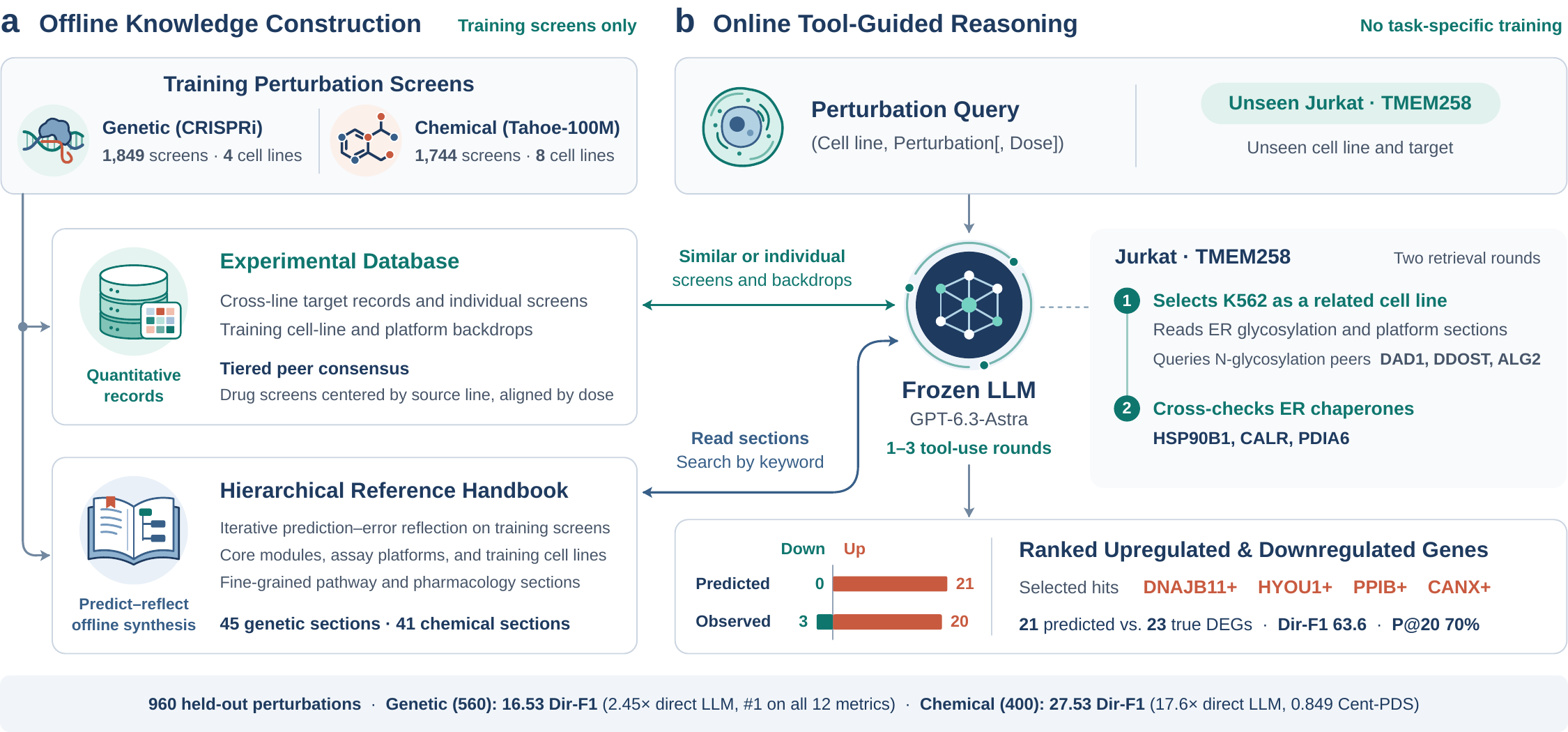}
    \caption{\textbf{Overview of \method.} \textbf{a}, Offline knowledge construction builds two complementary resources from training screens alone: a quantitative Experimental Database storing perturbation records, tiered peer consensus with source-cell-line centering and dose alignment for drugs, and training backdrops, alongside a Hierarchical Reference Handbook compiled through iterative prediction--error reflection and full-corpus expansion into Core principles, Assay Platform profiles, Training Cell-Line profiles, and pathway or pharmacology sections (Core plus 45 genetic and 41 chemical sections). \textbf{b}, Online inference uses a frozen LLM over up to three tool-use rounds to query the database and handbook before directly outputting ranked upregulated and downregulated gene lists, illustrated on an unseen knockdown (\texttt{TMEM258}) in unseen Jurkat cells.}
    \label{fig:architecture}
\end{figure*}

To unite biological reasoning with empirical perturbation atlases without training task-specific neural networks, we introduce \method\ (\Cref{fig:architecture}). \method\ separates offline knowledge construction from online inference. Offline, using training screens alone, it constructs two complementary resources: a quantitative experimental database that indexes signed differential expression records, tiered peer consensus, and training cell-line backdrops, and a hierarchical reference handbook synthesized via iterative prediction--error reflection on training perturbations followed by full-corpus integration across molecular pathways, assay platforms, and training cell-line biology. Online, given a cell line and a perturbation, frozen GPT-6.3-Astra queries both resources over up to three rounds of tool use and directly generates ranked upregulated and downregulated gene lists.

We evaluate \method\ across 960 held-out perturbations spanning 560 CRISPRi knockdowns and 400 Tahoe-100M drug treatments. On the genetic benchmark, \method\ ranks first across all twelve evaluation metrics simultaneously against direct prompting, a reflection-compiled static handbook, and nine task-specific baselines, achieving 16.53 directional F1, 9.60 rare-gene specificity F1, 34.13 top-20 precision, and 0.547 DEG-count correlation. On Tahoe-100M, \method\ achieves 27.53 macro directional F1 and ranks first in overall perturbation discrimination and DEG-count correlation. For unseen drugs in the eight training lines, it reaches 30.73 directional F1 and 0.610 within-cell-line discrimination. Across the four held-out cell lines, logged trajectories show that \method\ autonomously selects biologically homologous training cell lines as references without observing baseline expression.

\section{Related Work}

\paragraph{Expression-space virtual cell models.}
Most perturbation predictors operate directly in gene expression space, learning continuous mappings from baseline cellular states and perturbation descriptors to post-perturbation profiles. Generative and compositional latent models such as scVI~\citep{lopez2018deep}, scGen~\citep{lotfollahi2019scgen}, CPA~\citep{lotfollahi2023cpa}, and chemCPA~\citep{hetzel2022chemcpa} estimate additive or conditional shifts, whereas CellOT~\citep{bunne2023cellot} applies neural optimal transport across single-cell distributions. Graph-based models including GEARS~\citep{roohani2024predicting} and TxPert~\citep{wenkel2026txpert} propagate perturbation signals over co-expression and biological knowledge graphs. Recent foundation models such as Arc STATE~\citep{adduri2025state} and Arc PIE~\citep{verma2026pie} train set transformers and Perceiver-IO aggregators on large perturbation collections. Benchmark studies~\citep{ahlmann2025deep,vinas2025systema,wu2025perturbench} show that aggregate overlap can reflect generic stress templates rather than perturbation-specific biology, motivating joint evaluation of discrimination, rare-gene specificity, and response size. These neural and bio-embedding approaches require parametric training in expression space and measured baseline expression profiles for every evaluated cell line.

\paragraph{Language models in perturbation biology.}
Recent work has adapted LLMs to single-cell perturbation prediction~\citep{levine2024cell2sentence,zhang2025cellverse,rizvi2025scaling,wang2026cellgemma}. Many LLM methods follow the per-gene directional question-answering setting of PerturbQA~\citep{wu2025perturbqa}, evaluating candidate genes individually via retrieval, synthetic traces, or reinforcement learning~\citep{wei2025vcworld,fang2025cello1,phillips2025synthpert,istrate2025rbio1,wang2026aroma,kim2026pertreason,yuan2026core,chen2026cellduality,tang2026pertmind,deng2026perturbalign}. Pairwise questioning suits single-edge verification, yet it does not synthesize a globally ranked whole-transcriptome gene set or calibrate total response breadth across orders of magnitude in a single reasoning pass. Ripple~\citep{hong2026ripple} addresses this limitation by formulating genetic and chemical perturbation prediction directly as single-pass directional gene-set generation, post-training a 9B language model through supervised fine-tuning and reinforcement learning with a specificity-weighted set reward. Separately, verbal error reflection~\citep{shinn2023reflexion,yuksekgonul2025textgrad} and tool-using reasoning~\citep{yao2023react} allow frozen LLMs to distill structured domain principles from past mistakes and query external resources interactively. Adopting this directional gene-set formulation without updating model weights, \method\ combines iterative prediction--error reflection with a quantitative experimental database inside a bounded multi-turn tool loop for whole-transcriptome perturbation prediction.

\section{The \method\ Framework}
\label{sec:method}

Given a cell-line name $c$ and a perturbation $p$, either a CRISPRi target gene or a small-molecule compound with its concentration, \method\ predicts two ranked lists of official HGNC protein-coding symbols: upregulated genes $\hat{U}(p,c)$ and downregulated genes $\hat{D}(p,c)$, ordered from strongest to weakest expected response. Because genetic knockdowns and small-molecule pharmacology differ in molecular mechanisms and response scales, we instantiate two independent knowledge bases using the same procedure: one compiled solely from 1,849 CRISPRi training screens and one solely from 1,744 Tahoe-100M drug training screens. Below, we describe the offline Experimental Database (\Cref{sec:database}), offline Reference Handbook compilation via iterative reflection (\Cref{sec:handbook}), and online tool-guided reasoning (\Cref{sec:inference}).

\subsection{Quantitative Experimental Database}
\label{sec:database}

The Experimental Database indexes all training perturbation screens without fitting learned parameters. Each training record $(p_i, c_i)$ stores its signed differential expression vector $\mathbf{y}_i \in \{-1, 0, +1\}^V$ and continuous $\log_2\text{FC}$ profile over the modality's protein-coding vocabulary $V$, covering 1,849 screens across 1,399 unique targets in four cell lines for genetics and 1,744 screens across 218 compounds in eight cancer lines for drugs. The full index of training targets or compounds is provided in the system prompt so the LLM can select relevant records directly by name. Gene queries resolve bidirectional HGNC aliases such as \texttt{LARS} $\leftrightarrow$ \texttt{LARS1}, while drug lookup enforces exact case-insensitive name matching. Whenever the training database already contains cross-cell-line records for the queried perturbation $p$, those records are supplied directly with the query.

\paragraph{Tiered consensus aggregation.}
When the LLM requests a set of $n$ functionally related training perturbations, the database counts how many screens significantly upregulate ($k_{\text{up}}$) or downregulate ($k_{\text{dn}}$) each gene in $V$. A gene enters the consensus summary if its dominant direction occurs in at least $\max(2, \lceil 0.30 n \rceil)$ screens for $n \ge 3$, or at least 1 screen for $n \le 2$, and exceeds $1.5$ times its opposing count. Passing genes are organized into four support tiers at 100\%, 70--99\%, 50--69\%, and 30--49\%, ordered within each tier by support fraction and mean $|\log_2\text{FC}|$. For example, across five queried knockdowns of a shared protein complex, genes altered consistently in 5/5 screens appear in the 100\% tier, 4/5 in the 70--99\% tier, 3/5 in the 50--69\% tier, and 2/5 in the 30--49\% tier. When only a single screen is inspected, genes are grouped into magnitude tiers by $|\log_2\text{FC}|$. Genes that are rare globally, altered in fewer than 12\% of all training screens, yet recurrent within the queried group are highlighted separately as specificity markers. Conversely, genes showing opposing directions across the queried screens, where the minority count reaches at least 25\% of the majority count on genetics or 30\% on drugs, are placed in a separate contested list so the LLM can resolve their sign from the target cell context.

\paragraph{Separating drug-specific signal from cell-line response.}
In Tahoe-100M, the prediction target and evaluation ground truth are always the full, uncentered differential expression profile of query cell line $c$ under compound $p$. This full response combines two biological components: the target cell line's shared drug-stress and lineage transcriptional program, and the compound's drug-specific mechanism. Predicting a held-out cell line therefore still requires predicting both components.

Source-cell-line centering is applied strictly inside cross-line peer retrieval to prevent source-line backgrounds from leaking across cell lines. Each training cancer line in Tahoe-100M exhibits 81 to 292 highly recurrent line-specific responders that change repeatedly across compounds in that line, occurring in at least 20\% of within-line screens versus fewer than 10\% globally, such as \texttt{ABI3BP} downregulated in 99\% of A-172 screens or \texttt{APOA2} downregulated in 50\% of HepG2/C3A screens. Averaging raw hits across peer drug screens measured in other training lines would mistakenly mix those source lines' backgrounds into the query cell line as if they were universal drug effects. To disentangle the two signals cleanly, whenever the LLM queries a set of peer drug screens $\mathcal{M}$, the database returns both the raw peer consensus, listing peers measured in $c$ itself first when $c$ is a training line, and the source-cell-line-centered excess:
\begin{equation}
\Delta_g^{+}(\mathcal{M}) = \frac{1}{|\mathcal{M}|} \sum_{i \in \mathcal{M}} \left( \mathbb{I}[y_{i,g} = +1] - f_{c_i, g}^{+} \right), \qquad
\Delta_g^{-}(\mathcal{M}) = \frac{1}{|\mathcal{M}|} \sum_{i \in \mathcal{M}} \left( \mathbb{I}[y_{i,g} = -1] - f_{c_i, g}^{-} \right),
\label{eq:cl_centering}
\end{equation}
where $f_{c_i, g}^{+}$ and $f_{c_i, g}^{-}$ denote the empirical upregulation and downregulation frequencies of gene $g$ across all training screens in source cell line $c_i$. Genes with centered excess $\ge +18\%$ are highlighted as drug-specific effectors. Because same-dose cross-cell-line centered cosine concordance across 0.05, 0.5, and $5.0~\mu\text{M}$ is 2.24 times higher than cross-dose concordance across the 1,744 training screens (0.2378 vs.\ 0.1060), database returns annotate dose matches explicitly and display same-dose centered excess ($\ge +20\%$) separately whenever available.

\paragraph{Training backdrops and full-profile recombination.}
Alongside peer queries, the database provides empirical DEG frequency backdrops for every training cell line and assay platform, listing genes altered in at least 5\% of screens on HCT116, HEK293T, and X-Atlas/Orion, and at least 15\% on HepG2, K562, Replogle--Nadig, each Tahoe training line, and Pan-Tahoe. At inference time, the LLM recombines the purified drug-specific excess with the target line's backdrop when $c$ is a training line, or with a homologous training line's backdrop together with its own knowledge of lineage biology when $c$ is unseen, producing the full uncentered transcriptional shift.

\subsection{Hierarchical Reference Handbook via Iterative Reflection}
\label{sec:handbook}

Whereas the Experimental Database supplies exact quantitative records, the Reference Handbook distills mechanistic perturbation biology from training screens into a browsable, structured text (\Cref{fig:architecture}a and Appendix \Cref{tab:app_handbook}). Each modality's handbook comprises four volumes:
\begin{itemize}
    \item \textbf{Core Volume:} Resident in system context, defining shared downstream gene modules with canonical identifiers (10 for genetics, 25 mechanistic modules for drugs), response-size calibration rules, cross-cell-line reasoning principles across checkpoint competence, lineage identity, secretory load, and assay depth, and pharmacological dose and lineage-suppression patterns.
    \item \textbf{Volume I, Assay Platforms:} Characterizes platform-specific response breadth and common assay signatures across X-Atlas/Orion, Replogle--Nadig, and Tahoe-100M.
    \item \textbf{Volume II, Training Cell Lines:} Summarizes the driver genotypes, physiological state, and empirical DEG-count distributions of the four genetic and eight chemical training cell lines.
    \item \textbf{Volume III, Mechanistic and Pharmacological Sections:} Organizes molecular complexes, signaling pathways, and drug classes into single-topic sections (39 genetic and 32 chemical sections), integrating pathway logic, feedback loops, and cross-line polarity reversals into coherent biological prose.
\end{itemize}

Each handbook is compiled offline strictly from training screens in two stages: iterative prediction--error reflection on training perturbations to derive foundational biological chapters, followed by full-corpus expansion and modular organization across all training screens.

\paragraph{Stage 1: Iterative predict--diagnose--reflect compilation.}
Rather than summarizing training screens passively, \method\ learns mechanistic rules directly from its own prediction errors on training data. Across sequential rounds of 40 disjoint training perturbations, 6 rounds covering 240 genetic targets and 4 rounds covering 160 drug screens, frozen GPT-6.3-Astra performs a three-step reflection loop for every training screen. First, it predicts upregulated and downregulated genes using only the current handbook. Second, it compares its prediction against the training ground-truth DEG table to audit true positives, false positives, false negatives, and sign flips. Third, it authors per-perturbation biological reflections explaining why specific biological expectations succeeded or failed in that cellular context.

Concrete training reflections illustrate how this loop corrects textbook overgeneralizations. On \texttt{EIF2B2} knockdown in K562, zero-shot prediction correctly identified ATF4 and serine-biosynthesis integrated stress response genes (\texttt{PHGDH}, \texttt{PSAT1}, \texttt{SHMT2}, \texttt{MTHFD2}, \texttt{DDIT3}), yet falsely predicted 15 aminoacyl-tRNA synthetases (\texttt{CARS1}, \texttt{SARS1}, \texttt{AARS1}, \texttt{GARS1}) and \texttt{CDKN1A} while missing nucleolar and mitoribosomal repression (\texttt{BOP1}, \texttt{PES1}, \texttt{MRPS28}). Diagnosing this mismatch yielded two transferable rules: direct eIF2B loss activates ATF4 without depleting charged tRNAs, making tRNA-synthetase induction conditional rather than obligatory, and p53-null K562 suppresses \texttt{CDKN1A}. Similarly, on \texttt{Pitavastatin} at $5.0~\mu\text{M}$ in renal carcinoma A498, zero-shot prediction upregulated 24 canonical SREBP2 cholesterol-synthesis genes (\texttt{HMGCS1}, \texttt{HMGCR}, \texttt{INSIG1}, \texttt{LDLR}, \texttt{SQLE}), all of which were false positives. Reflecting on this error showed that in lipid-rich A498 cells, HMGCR inhibition drives geranylgeranyl-depletion Rho--YAP/TAZ and caveolar collapse (\texttt{CCN1}, \texttt{AMOTL2}, \texttt{CAV1}, \texttt{CAV2}, \texttt{CAVIN1} downregulated) without obligatory bulk SREBP2 induction. Across all rounds, this process yields 5,188 accepted high-confidence reflections on genetics and 4,482 on drugs, which are consolidated into 14 foundational genetic pathway chapters and 10 foundational pharmacological chapters.

\paragraph{Stage 2: Full-corpus expansion, artifact filtering, and modular organization.}
Next, we expand these reflection-derived chapters across the complete training atlases of 1,849 genetic and 1,744 drug screens through four transparent steps:
\begin{enumerate}
    \item \textbf{Extracting reproducible corpus patterns and filtering unexpressed-target artifacts.} On genetics, we extract training knockdowns with at least 15 DEGs while requiring the target gene itself to be basally expressed in that training line, with $\text{ctrl\_mean} \ge 0.05$. This expression threshold removes technical artifacts in which CRISPRi targets tissue-restricted genes that are silent in the assayed line, such as pancreatic \texttt{PNLIPRP3}, skeletal-muscle \texttt{PGAM2}, or B-cell \texttt{CLEC17A} in HEK293T, where apparent differential expression reflects off-target or batch effects rather than loss of target function. On drugs, recurrent drug-specific signatures are extracted via source-cell-line-centered excess (\Cref{eq:cl_centering}).
    \item \textbf{Cataloging cross-cell-line sign reversals.} Whenever the same training perturbation tested across multiple training lines drives genes significantly upward in one line and significantly downward in another, the opposing-sign divergence is cataloged explicitly. For example, knocking down the 60S ribosomal subunit \texttt{RPL6} alters 2,401 genes in K562 and 2,425 genes in HepG2, with 128 genes reversing sign between the two lines: in p53-competent HepG2, ribosomal stress induces \texttt{FDXR} and represses replication and kinetochore genes including \texttt{NDC80}, \texttt{RAD51AP1}, \texttt{CHEK1}, and \texttt{BRCA1}, whereas in p53-deficient K562, \texttt{FDXR} falls while those same genes rise; \texttt{RPL17} shows 119 analogous reversals. Across both training corpora, this analysis extracts 83 expressed genetic discoveries and 35 cross-line sign reversals, alongside 75 centered drug signatures and 25 cell-line divergences.
    \item \textbf{Authoring shared volumes and non-overlapping topic sections.} GPT-6.3-Astra compiles the Core Volume, Volume~I for Assay Platforms, and Volume~II for Training Cell Lines, then partitions the reflection chapters and full-corpus findings into 39 genetic and 32 chemical single-topic Volume~III sections so each molecular complex, pathway, or drug class resides in one dedicated section without scattered or overlapping coverage.
    \item \textbf{Canonical shared gene modules.} Because many distinct perturbations converge on the same downstream transcriptional programs, the Core Volume assigns each shared gene roster a short module code (\texttt{[MOD-*]} for genetic modules and \texttt{[DMOD-*]} for drug modules, where \texttt{MOD} stands for module and \texttt{DMOD} for drug module) instead of copying identical 30-to-60-gene lists into dozens of sections. For example, \texttt{[MOD-P53]} lists the core p53 arrest genes \texttt{CDKN1A}, \texttt{MDM2}, \texttt{GADD45A}, \texttt{BTG2}, \texttt{FDXR}, \texttt{SESN1}, \texttt{SESN2}, and \texttt{BBC3}; \texttt{[MOD-E2F-REP]} (E2F DNA-replication module) lists \texttt{E2F1}, \texttt{MCM2}--\texttt{MCM8}, \texttt{PCNA}, \texttt{RRM2}, \texttt{TYMS}, \texttt{BRCA1}, \texttt{RAD51}, and \texttt{CHEK1}; \texttt{[DMOD-ERK]} lists MAPK/ERK targets \texttt{DUSP4/5/6}, \texttt{SPRY2/4}, \texttt{ETV4/5}, \texttt{CCND1}, \texttt{EGR1}, and \texttt{FOS}; and \texttt{[DMOD-LIPID]} lists sterol and lipogenesis genes \texttt{FASN}, \texttt{SCD}, \texttt{HMGCS1}, \texttt{HMGCR}, \texttt{LDLR}, and \texttt{INSIG1}. During final editing against the Core Volume and Table of Contents, Volume~III sections cite these module codes, for instance noting activation of \texttt{[MOD-P53]} and repression of \texttt{[MOD-E2F-REP]} in p53-competent lines, alongside target-specific effectors, totaling 683 module citations across genetics and 807 across drugs.
\end{enumerate}

The finalized handbooks total 120,674 words across 45 sections plus Core for genetics and 110,967 words across 41 sections plus Core for drugs, with zero mentions of the four held-out test cell lines.

\subsection{Online Tool-Guided Reasoning}
\label{sec:inference}

At inference time, frozen GPT-6.3-Astra operates inside a single multi-turn session bounded to at most three tool-use rounds, comprising up to two retrieval rounds followed by structured submission (\Cref{fig:architecture}b). Its system prompt holds the Core Volume, the hierarchical Handbook Table of Contents, and the index of available training targets or drugs. To investigate a query $(c, p)$, the model invokes any combination of five optional retrieval tools in parallel:
\begin{enumerate}
    \item \textbf{Read handbook sections:} opens the full text of any chosen platform, training cell-line, or pathway sections in parallel.
    \item \textbf{Search handbook:} runs up to three targeted keyword queries and returns at most five rarity-weighted snippets of up to 75 words each, labeled with their owning section identifier.
    \item \textbf{Query similar experiments:} aggregates any LLM-selected training targets or drugs from the Experimental Database into tiered consensus summaries.
    \item \textbf{Query individual experiments:} inspects individual training records without averaging, allowing contrastive checks of antagonists, upstream or downstream pathway nodes, and distinct complex subunits.
    \item \textbf{Query training backdrop:} retrieves the empirical DEG frequency table for a selected training cell line or assay platform.
\end{enumerate}

In the first round, the model typically reads relevant handbook sections and queries experimental peers or individual controls in parallel. Based on the returned evidence, it either executes a second targeted follow-up round, for example probing an unexpected pathway branch or contrastive regulator, or submits its prediction directly. Within at most three rounds, the model outputs the final ranked upregulated and downregulated HGNC gene lists directly via a structured submission tool. All predictions are evaluated directly on the raw LLM output without downstream regression or unseen-line expression filtering.

\section{Experimental Setup}
\label{sec:setup}

\subsection{Dual-Modality Benchmarks}

\begin{figure*}[t]
    \centering
    \includegraphics[width=\textwidth]{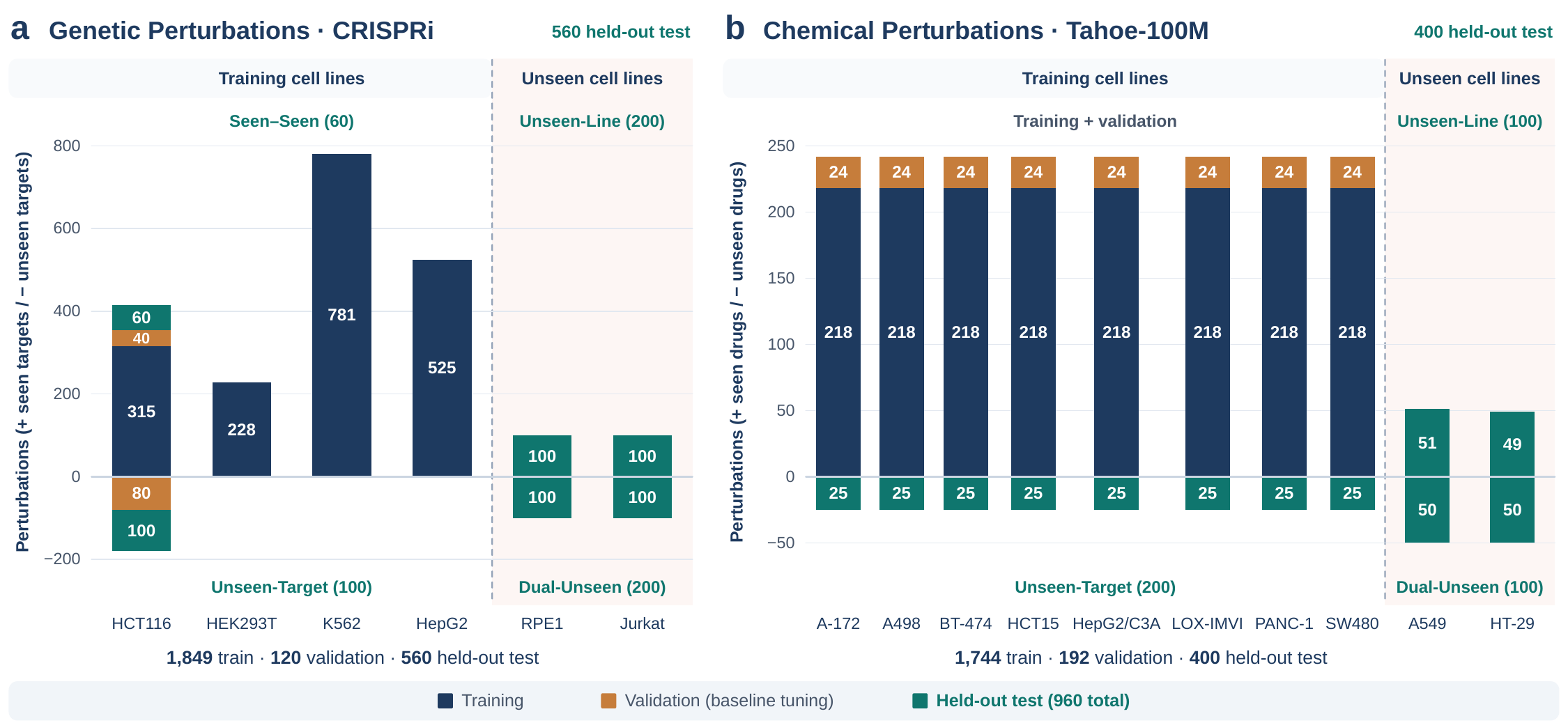}
    \caption{\textbf{Four-quadrant benchmark partitions across 960 held-out perturbations.} \textbf{a}, Genetic CRISPRi benchmark spanning six human cell lines across Replogle--Nadig and X-Atlas/Orion, with 1,849 training screens across four lines and 560 held-out test perturbations across HCT116-Test (160), RPE1-OOD (200), and Jurkat-OOD (200). \textbf{b}, Chemical Tahoe-100M benchmark spanning ten cancer cell lines, with 1,744 training screens across eight lines and 400 test queries split equally between held-out drugs in training lines and held-out cell lines (A549 and HT-29). Dashed lines separate training cell lines from unseen test cell lines.}
    \label{fig:splits}
\end{figure*}

We evaluate \method\ across 960 held-out perturbations derived from standardized Arc Institute pseudobulk differential expression tables covering Replogle--Nadig~\citep{replogle2022mapping,nadig2025transcriptome}, X-Atlas/Orion~\citep{huang2025xatlas}, and Tahoe-100M~\citep{zhang2025tahoe} (\Cref{fig:splits} and Appendix \Cref{tab:app_splits}). Target and cell-line novelty partition the evaluation into four disjoint quadrants: Seen--Seen, Unseen-Target, Unseen-Line, and Dual-Unseen, with the drug benchmark spanning the latter three.

The genetic track contains 1,849 training screens across 1,399 unique targets in HCT116, HEK293T, K562, and HepG2, 120 HCT116 validation screens used for baseline threshold calibration, and 560 held-out test perturbations spanning HCT116-Test, unseen RPE1-OOD, and unseen Jurkat-OOD across 516 distinct targets, including 300 queries on targets absent from training. The chemical track contains 1,744 training screens across 218 compounds and 192 validation screens across 24 compounds in eight cancer lines. Held-out testing comprises 200 queries across 50 unseen compounds in those eight lines, at 25 queries per line, and 200 queries across 139 compounds in held-out A549 and HT-29 cells, with 101 and 99 queries respectively. Each drug query specifies a cell line, compound, and dose; Appendix~\ref{app:splits} summarizes preprocessing thresholds, partition counts, and handbook structure.

\subsection{Evaluation Metrics}
\label{sec:metrics}

Before scoring each perturbation, all predicted and ground-truth symbols are uppercased and deduplicated while preserving rank order. Following the directional gene-set evaluation protocol of Ripple~\citep{hong2026ripple} together with Systema's centered perturbation discrimination metric~\citep{vinas2025systema}, we evaluate set overlap, rare-gene specificity, top-20 ranking, sign accuracy, perturbation discrimination, and response-size calibration jointly. Any symbol placed in both predicted lists is removed from both so that $\hat{U} \cap \hat{D} = \emptyset$, and ground-truth sets satisfy $U \cap D = \emptyset$. On genetic CRISPRi screens, the targeted gene $g^*$ itself is excluded from predicted and ground-truth sets. Let $\hat{u} = (\hat{u}_1, \dots, \hat{u}_{|\hat{U}|})$ and $\hat{d} = (\hat{d}_1, \dots, \hat{d}_{|\hat{D}|})$ denote the ordered predicted lists with underlying sets $\hat{U}$ and $\hat{D}$, and let $U$ and $D$ denote the ground-truth upregulated and downregulated sets. Percentage metrics are multiplied by 100 when reported. Overall benchmark scores are unweighted macro-averages across test suites, spanning three suites on genetics and two on drugs.

\paragraph{Directional F1 (Dir-F1).}
Counting exact symbol-and-sign true positives $\text{TP} = |\hat{U} \cap U| + |\hat{D} \cap D|$,
\begin{equation}
\text{Dir-F1} = \frac{2\,\text{TP}}{(|\hat{U}| + |\hat{D}|) + (|U| + |D|)},
\label{eq:dir_f1}
\end{equation}
with $\text{Dir-F1} = 0$ if all sets are empty.

\paragraph{Inverse-frequency-weighted F1 (IDF-F1).}
To downweight ubiquitous stress genes, each gene $g$ receives an inverse-frequency weight from its empirical non-test DEG prevalence $f_g \in [0, 1]$, with $f_g = 0$ and $w_g = 1$ for genes absent from the reference pool:
\begin{equation}
w_g = \frac{1}{\log_2(2 + 50\, f_g)}, \qquad
\text{IDF-F1} = \frac{2\!\left(\sum_{g \in \hat{U} \cap U} w_g + \sum_{g \in \hat{D} \cap D} w_g\right)}{\sum_{g \in \hat{U} \cup \hat{D}} w_g + \sum_{g \in U \cup D} w_g}.
\label{eq:idf_f1}
\end{equation}

\paragraph{Specificity F1 (SpecF1) and True-SpecF1.}
Let $\mathcal{R} = \{g : f_g < 0.10\}$ be the set of rare genes altered in fewer than 10\% of non-test screens, and let $\mathcal{R}_{\text{true}} = \{g : f_g < 0.10 \land f_g^{\text{suite}} < 0.10\}$ further require empirical prevalence below 10\% within the evaluated test suite itself. Restricting each set to $\mathcal{S} \in \{\mathcal{R}, \mathcal{R}_{\text{true}}\}$ yields
\begin{equation}
\text{SpecF1}(\mathcal{S}) = \frac{2\left(|\hat{U} \cap U \cap \mathcal{S}| + |\hat{D} \cap D \cap \mathcal{S}|\right)}{|\hat{U} \cap \mathcal{S}| + |\hat{D} \cap \mathcal{S}| + |U \cap \mathcal{S}| + |D \cap \mathcal{S}|},
\label{eq:spec_f1}
\end{equation}
evaluated as 0 when $|U \cap \mathcal{S}| + |D \cap \mathcal{S}| = 0$ on suite averages, while the unseen-target subset score U-TrueSp in \Cref{tab:main_gene560} averages over screens containing at least one gene in $(U \cup D) \cap \mathcal{R}_{\text{true}}$.

\paragraph{Interleaved top-20 precision (P@20).}
To evaluate ranking quality across both regulatory directions simultaneously, we construct an interleaved top-20 list $T_{20}$ by alternating entries from $\hat{u}$ and $\hat{d}$ in rank order: $(\hat{u}_1, +), (\hat{d}_1, -), (\hat{u}_2, +), (\hat{d}_2, -), \dots$, filling remaining slots from the longer list if one list ends before 10 entries, up to $|T_{20}| = \min(20, |\hat{U}| + |\hat{D}|)$. Then
\begin{equation}
\text{P@20} = \frac{1}{|T_{20}|} \sum_{(g, s) \in T_{20}} \mathbb{I}\!\left[(s = + \land g \in U) \lor (s = - \land g \in D)\right],
\label{eq:p20}
\end{equation}
with $\text{P@20} = 0$ if $|T_{20}| = 0$.

\paragraph{Directional accuracy (DirAcc).}
Among genes correctly identified as differentially expressed regardless of sign, let $\text{OPP} = |\hat{U} \cap D| + |\hat{D} \cap U|$ denote opposite-sign matches. Then
\begin{equation}
\text{DirAcc} = \frac{\text{TP}}{\text{TP} + \text{OPP}},
\label{eq:dir_acc}
\end{equation}
averaged over all perturbations with at least one matched gene ($\text{TP} + \text{OPP} > 0$).

\paragraph{Centered Perturbation Discrimination Score (Cent-PDS) and Within-CL Cent-PDS.}
Following Systema~\citep{vinas2025systema}, for a cohort of $N$ perturbations over their union gene vocabulary $V_{\text{union}}$, we assemble signed ternary matrices $P, G \in \{-1, 0, +1\}^{N \times |V_{\text{union}}|}$ with $P_{i,g} = +1$ if $g \in \hat{U}_i$, $-1$ if $g \in \hat{D}_i$, and $0$ otherwise, and analogously for $G_{i,g}$. Both matrices are column mean-centered across the cohort,
\begin{equation}
\tilde{P}_i = P_i - \frac{1}{N}\sum_{j=1}^{N} P_j, \qquad
\tilde{G}_i = G_i - \frac{1}{N}\sum_{j=1}^{N} G_j,
\label{eq:pds_center}
\end{equation}
and scored via pairwise cosine similarity $S_{i,j} = \cos(\tilde{P}_i, \tilde{G}_j)$ using an L2-norm floor of $10^{-8}$. Letting $r_{i,i} \in [1, N]$ denote the ascending midrank of the self-match $S_{i,i}$ within row $S_{i,\cdot}$,
\begin{equation}
\text{Cent-PDS} = \frac{1}{N}\sum_{i=1}^{N} \frac{r_{i,i} - 1}{N - 1} \in [0, 1].
\label{eq:cent_pds}
\end{equation}
A constant predictor yields $\tilde{P}_i = \mathbf{0}$ and scores exactly $0.500$. On CRISPRi suites, excluding the target gene $g^*$ whenever it appears in a constant template introduces 1-gene row differences that slightly shift Systema-Mean from 0.500 to 0.494 and Size-Corr to $-0.070$. On the three genetic suites, each suite contains a single cell line, so Cent-PDS measures within-cell-line discrimination directly. On multi-line chemical suites, we additionally compute Within-CL Cent-PDS by evaluating \Cref{eq:pds_center,eq:cent_pds} strictly within each individual cancer cell line and macro-averaging across lines, isolating drug discrimination from cell-line identity.

\paragraph{DEG-count correlation (Size-Corr).}
To measure response-breadth calibration across focal and broad perturbations, Size-Corr computes the Spearman rank correlation within each test suite $s$ between predicted and observed total DEG counts,
\begin{equation}
\text{Size-Corr}_s = \rho_{\text{Spearman}}\!\left(\{|\hat{U}_i| + |\hat{D}_i|\}_{i \in s},\; \{|U_i| + |D_i|\}_{i \in s}\right),
\label{eq:size_corr}
\end{equation}
and macro-averages $\text{Size-Corr}_s$ across suites.

\subsection{Baselines and Training Protocol}
\label{sec:baselines}

We compare \method\ against two frozen-LLM baselines and nine task-specific baselines per modality evaluated on the same splits. The output vocabularies of the nine task-specific baselines contain only genes observed as DEGs in training screens, comprising $G = 9{,}420$ genes for genetics and $G = 12{,}346$ for drugs. Unperturbed control baseline profiles $\mu_0$ for all six genetic and ten chemical cell lines are extracted strictly from control cells and supplied to all seven expression-space and bio-embedding baselines per modality; Systema-Mean, Prompt-Ridge, and all LLM methods do not access $\mu_0$ for unseen test cell lines. For genes, the 512-d biological target vector concatenates 256-d SVD 3B ESM-2 embeddings~\citep{lin2023esm2} with 256-d TF-IDF SVD Gene Ontology annotations, while BioEmb-Ridge, scVI-Latent, VCC-MLP, Arc STATE, and Arc PIE-PerceiverIO additionally take raw 2,560-d L2-normalized ESM-2 embeddings. For drugs, the 413-d compound vector concatenates 256-d SVD Morgan fingerprints, 128-d SVD protein-target ESM-2 embeddings, 26-d fine-grained mechanism-of-action indicators, and 3-d log-dose encodings, while the expression-space baselines additionally receive raw 2,048-bit Morgan fingerprints.

\paragraph{Multi-task training and validation threshold calibration.}
To establish strong task-specific comparators on directional DEG calling, the supervised deep models TxPert-KG-GAT, VCC-MLP, chemCPA, and Arc PIE-PerceiverIO are co-trained with PIE's multi-task objective combining per-screen class-balanced 2-class DE cross-entropy $\mathcal{L}_{\text{DE}}$ with inverse class-frequency weights capped at 10, Huber $\log_2\text{FC}$ regression $\mathcal{L}_{\text{LFC}}$ weighted $1.0$ on true DE genes plus $0.25$ across all genes, and a directional sign hinge loss $\mathcal{L}_{\text{dir}}$ on true DE genes; Arc STATE-DEHead adds $\mathcal{L}_{\text{DE}}$ and $\mathcal{L}_{\text{dir}}$ onto STATE's distributional objective. Neural models train with AdamW, cosine learning-rate annealing, gradient clipping, validation Dir-F1 checkpoint selection, and fixed random seed 42. For each task-specific baseline, we select the ranking score and threshold $\tau$ that maximize validation Dir-F1. We use the magnitude of the signed prediction $|\hat{\ell}_{i,g}|$ and, when a DE probability is available, also consider $p^{\text{DE}}_{i,g}$ and $p^{\text{DE}}_{i,g}(0.25 + \text{clip}(|\hat{\ell}_{i,g}|, 0, 4))$. At validation and test time, we retain every gene in the training vocabulary with score $\geq\tau$ and nonzero $\hat{\ell}_{i,g}$, assign direction by its sign, and rank each list by descending score. LLM predictions are scored directly on their submitted ranked gene lists.

\paragraph{Comparator definitions.}
\begin{itemize}
    \item \textbf{GPT-6.3-Astra (Direct) and Static Textbook:} Frozen GPT-6.3-Astra prompted directly without external resources at $N = 0$, and frozen GPT-6.3-Astra given only the Stage-1 reflection-compiled static handbook, covering $N = 240$ genetic or $N = 160$ drug screens, without the Experimental Database or multi-turn retrieval tools.
    \item \textbf{Systema-Mean~\citep{vinas2025systema}:} Non-parametric training-set average of signed indicators and marginal DE frequencies, outputting a single constant template for every query without $\mu_0$ or biological features.
    \item \textbf{Prompt-Ridge:} Dual kernel Ridge regression trained solely on one-hot perturbation and cell-line indicators without $\mu_0$ or biological features, tuning $\alpha \in \{2, 10, 50\}$ on validation Dir-F1. For unseen perturbations in a seen cell line, the perturbation indicators are zero, so the model predicts that training cell line's mean response. For unseen perturbations in an unseen cell line, it collapses to the global training intercept.
    \item \textbf{BioEmb-Ridge:} Dual kernel Ridge regression concatenating biological target or compound features, L2-normalized $\log(1+\mu_0)$, and weighted perturbation indicators to jointly predict signed DEG indicators and DE probabilities, tuning $\alpha \in \{5, 20, 80, 250\}$ on validation Dir-F1.
    \item \textbf{scVI-Latent~\citep{lopez2018deep}:} Two-stage Negative Binomial VAE trained strictly on training pseudobulk counts, excluding unseen cell lines from VAE fitting, coupled with Ridge regression predicting latent perturbation shifts $\Delta z$ added to $z_{\text{ctrl}}(\mu_0)$ before decoding $\hat{\ell}$.
    \item \textbf{chemCPA~\citep{hetzel2022chemcpa} (drugs only):} Compositional latent autoencoder encoding basal $\log(1+\mu_0)$ and drug structure separately into 128-d latents, modulating the drug latent through a nonlinear sigmoid dose network, adding $z_{\text{basal}} + z_{\text{drug}}$, and decoding expression reconstruction jointly with $\mathcal{L}_{\text{DE}} + \mathcal{L}_{\text{LFC}} + \mathcal{L}_{\text{dir}}$.
    \item \textbf{TxPert-KG-GAT~\citep{wenkel2026txpert} (genetics only):} Two-layer sparse GATv2 network propagating 512-d ESM-2 and GO target features across a 16-nearest-neighbor biological similarity graph weighted $0.65\text{ GO} + 0.35\text{ ESM}$, fused additively with a control-expression encoder through SwiGLU residual blocks into dual LFC and DE heads.
    \item \textbf{VCC-MLP:} Four-block 768-d SwiGLU residual network using feature-wise linear modulation to condition perturbation features on encoded $\log(1+\mu_0)$ before dual LFC and DE heads.
    \item \textbf{Arc STATE-Canonical and Arc STATE-DEHead~\citep{adduri2025state}:} Arc STATE is an 8-layer permutation-equivariant bidirectional Llama Set Transformer over 32-cell expression sets trained with vectorized optimal-transport energy distance and mean-expression Huber reconstruction loss. \textbf{Arc STATE-Canonical} follows this original distributional formulation and thresholds predicted $\log_2\text{FC}$ directly. Because distributional transport alone under-optimizes discrete gene-level DE calling, we also train an upgraded variant, \textbf{Arc STATE-DEHead}, which adds a linear per-gene DE classification head on the set-pooled representation co-trained with $1.5\,\mathcal{L}_{\text{DE}} + 0.5\,\mathcal{L}_{\text{dir}}$. With the DE head, macro Dir-F1 increases from 7.05 to 12.79 on genetics and from 15.03 to 23.88 on drugs.
    \item \textbf{Arc PIE-PerceiverIO~\citep{verma2026pie}:} PIE is Arc Institute's cross-context perturbation model, and Perceiver~IO is its core cross-attention encoder--processor--decoder neural backbone. A 2-layer cross-attention encoder projects three multi-source tokens into 64 shared latents: ESM-2, GO, and $\hat{\mu}_0$ for genetics, or Morgan fingerprint, compound metadata, and $\hat{\mu}_0$ for drugs. A 4-layer self-attention processor integrates global context, and a 2-layer cross-attention decoder queries all $G$ output genes via their 512-d biological embeddings. Per-gene basal expression and strict leave-one-out donor and context evidence statistics, trained with 50\% response dropout for unseen-target and unseen-line generalization, are injected via zero-initialized residual adapters before the DE and LFC heads.
\end{itemize}

\section{Results}
\label{sec:results}

\subsection{\method\ Leads on All Twelve Reported Genetic Metrics}
\label{sec:res_gene560}

\begin{table*}[ht!]
\centering
\small
\setlength{\tabcolsep}{3.4pt}
\caption{\textbf{Complete 560-perturbation genetic benchmark (three-suite macro average).} Aggregates all 560 held-out CRISPRi perturbations across HCT116-Test (160), RPE1-OOD (200), and Jurkat-OOD (200), comprising 260 queries on cross-line targets and 300 on unseen targets. ``Unseen $\mu_0$'' indicates whether the model uses measured baseline expression profiles for unseen test cell lines (RPE1, Jurkat); ``U-'' columns report metrics for the 300 unseen-target queries. CellCodex uses a frozen LLM (GPT-6.3-Astra) without task-specific training. Best values among full-data ($N = 1{,}849$) models are in bold.}
\label{tab:main_gene560}
\resizebox{\textwidth}{!}{%
\begin{tabular}{lrc|ccccccc|ccccc}
\toprule
Model & $N$ & Unseen $\mu_0$ & Dir-F1 & IDF-F1 & SpecF1 & P@20 & DirAcc & Cent-PDS & Size-Corr & U-F1 & U-Spec & U-TrueSp & U-P@20 & U-PDS \\
\midrule
GPT-6.3-Astra (Direct) & 0 & No & 6.76 & 5.31 & 2.54 & 18.22 & 82.2\% & 0.685 & 0.442 & 5.58 & 2.21 & 1.37 & 11.3 & 0.652 \\
Static Textbook & 240 & No & 10.10 & 8.28 & 4.33 & 23.13 & 88.1\% & 0.736 & 0.529 & 7.27 & 2.98 & 1.87 & 13.9 & 0.647 \\
\midrule
Systema-Mean (Full) & 1,849 & No & 10.84 & 8.73 & 0.00 & 20.61 & 81.4\% & 0.494 & $-$0.070 & 8.40 & 0.00 & 0.00 & 13.2 & 0.485 \\
Prompt-Ridge (Full) & 1,849 & No & 14.00 & 12.23 & 6.08 & 25.49 & 86.5\% & 0.668 & 0.408 & 8.86 & 1.05 & 0.39 & 14.6 & 0.483 \\
scVI-Latent (Full) & 1,849 & Yes & 8.22 & 6.85 & 5.04 & 13.35 & 75.0\% & 0.558 & 0.283 & 4.86 & 2.70 & 1.45 & 8.6 & 0.527 \\
Arc STATE-Canonical (Full) & 1,849 & Yes & 7.05 & 5.87 & 3.79 & 13.01 & 89.4\% & 0.670 & 0.394 & 2.95 & 1.18 & 0.82 & 6.0 & 0.559 \\
Arc STATE-DEHead (Full) & 1,849 & Yes & 12.79 & 11.47 & 7.78 & 22.85 & 86.4\% & 0.688 & 0.366 & 6.20 & 2.70 & 1.69 & 11.4 & 0.548 \\
VCC-MLP (Full) & 1,849 & Yes & 12.70 & 11.26 & 7.95 & 24.24 & 88.9\% & 0.719 & 0.415 & 5.82 & 2.61 & 1.83 & 12.0 & 0.564 \\
TxPert-KG-GAT (Full) & 1,849 & Yes & 13.76 & 12.29 & 8.65 & 24.14 & 88.3\% & 0.714 & 0.391 & 7.22 & 3.30 & 2.27 & 12.8 & 0.566 \\
Arc PIE-PerceiverIO (Full) & 1,849 & Yes & 13.88 & 12.55 & 8.73 & 29.35 & 81.3\% & 0.670 & 0.360 & 7.18 & 3.55 & 1.52 & 14.4 & 0.519 \\
BioEmb-Ridge (Full) & 1,849 & Yes & 14.06 & 12.32 & 6.44 & 28.66 & 87.7\% & 0.702 & 0.364 & 9.07 & 2.74 & 1.45 & 16.4 & 0.610 \\
\midrule
\rowcolor{RowHighlight} \textbf{CellCodex (Ours)} & 1,849 & \textbf{No} & \textbf{16.53} & \textbf{14.50} & \textbf{9.60} & \textbf{34.13} & \textbf{92.9\%} & \textbf{0.794} & \textbf{0.547} & \textbf{10.63} & \textbf{5.39} & \textbf{3.66} & \textbf{20.8} & \textbf{0.694} \\
\bottomrule
\end{tabular}}
\end{table*}

\begin{figure*}[t]
    \centering
    \includegraphics[width=\textwidth]{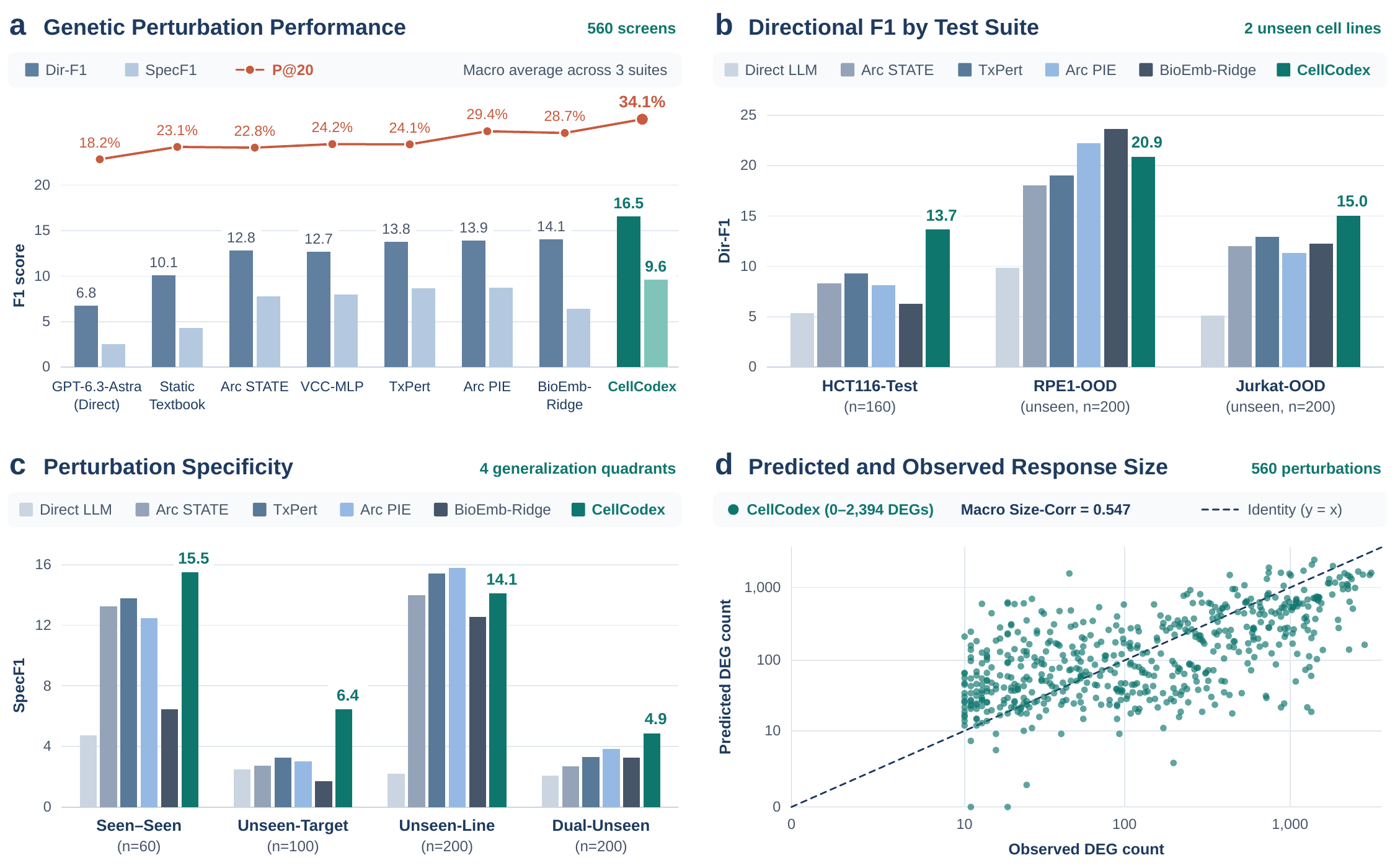}
    \caption{\textbf{Genetic perturbation benchmark across 560 held-out CRISPRi screens.} \textbf{a}, Three-suite macro performance (Dir-F1, SpecF1, and P@20) comparing \method\ against direct GPT-6.3-Astra prompting, static textbooks, and retrained baselines. \textbf{b}, Per-suite Dir-F1 across HCT116-Test, unseen RPE1-OOD, and unseen Jurkat-OOD. \textbf{c}, Four-quadrant SpecF1 across Seen--Seen, Unseen-Target, Unseen-Line, and Dual-Unseen partitions. \textbf{d}, Predicted and observed DEG counts for \method\ on $\log_{10}(1+n)$ axes. The dashed line indicates exact agreement. Arc STATE denotes STATE-DEHead in Figures~3 and~4.}
    \label{fig:gene560}
\end{figure*}

Across all 560 held-out CRISPRi perturbations, \method\ ranks first on all twelve overall and unseen-target metrics simultaneously (\Cref{tab:main_gene560}, \Cref{fig:gene560}, and Appendix \Cref{tab:app_gene560_suites}). Its three-suite macro Dir-F1 of 16.53 is 2.45 times the direct prompting score of 6.76, ahead of the strongest task-specific baselines BioEmb-Ridge at 14.06, Prompt-Ridge at 14.00, and Arc PIE at 13.88.

By test suite, \method\ ranks first on all four reported metrics across both HCT116-Test and unprofiled Jurkat-OOD, achieving 13.66 Dir-F1 on HCT116 against 6.30 for BioEmb-Ridge and 15.04 on Jurkat against 12.24 (\Cref{fig:gene560}b and Appendix \Cref{tab:app_gene560_suites}). On unprofiled RPE1-OOD, \method\ also leads in P@20 at 48.3 and Cent-PDS at 0.787 without observing RPE1 baseline expression, while baselines with access to RPE1 $\mu_0$ obtain higher Dir-F1 and SpecF1, led by BioEmb-Ridge at 23.63 Dir-F1 versus 20.89 for \method\ and Arc PIE at 12.13 SpecF1 versus 9.62.

The rare-gene gain widens on the 300 unseen-target queries, where \method\ reaches 5.39 SpecF1, 52\% above the strongest baseline Arc PIE at 3.55, alongside 3.66 True-SpecF1 against 2.27 for TxPert (\Cref{tab:main_gene560} and \Cref{fig:gene560}c). Across all 560 knockdowns, predicted response sizes span 0 to 2,394 genes with a macro Spearman correlation of 0.547 against observed counts (\Cref{fig:gene560}d).

\subsection{\method\ Generalizes Across 400 Tahoe-100M Chemical Perturbations}
\label{sec:res_drug400}

\begin{table*}[ht!]
\centering
\small
\setlength{\tabcolsep}{2.65pt}
\caption{\textbf{Complete 400-perturbation Tahoe-100M chemical benchmark.} The two suites comprise 200 queries for 50 held-out compounds in eight training lines and 200 queries for 139 compounds in A549 and HT-29. ``U-$\mu_0$'' indicates whether the model uses measured baseline expression profiles for A549 and HT-29. PDS centers across each suite. W-PDS centers and ranks within each cell line, then averages across lines. Best values among full-data ($N = 1{,}744$) models are in bold.}
\label{tab:main_drug400}
\resizebox{\textwidth}{!}{%
\begin{tabular}{lrc|ccccc|cccccc|ccccc}
\toprule
& & & \multicolumn{5}{c|}{Held-out drugs (200)} & \multicolumn{6}{c|}{Held-out cell lines (200)} & \multicolumn{5}{c}{Two-Suite Macro (400)} \\
Model & $N$ & U-$\mu_0$ & F1 & Spec & P@20 & PDS & W-PDS & F1 & Spec & P@20 & DirAcc & PDS & W-PDS & Dir-F1 & SpecF1 & P@20 & DirAcc & PDS \\
\midrule
GPT-6.3-Astra (Direct) & 0 & No & 1.66 & 0.59 & 15.0 & 0.562 & 0.573 & 1.47 & 0.55 & 14.2 & 56.7\% & 0.574 & 0.579 & 1.57 & 0.57 & 14.6 & 58.3\% & 0.568 \\
Static Textbook & 160 & No & 4.03 & 2.28 & 24.5 & 0.681 & 0.566 & 2.96 & 1.08 & 19.9 & 67.3\% & 0.575 & 0.579 & 3.50 & 1.68 & 22.2 & 70.7\% & 0.628 \\
\midrule
Systema-Mean & 1,744 & No & 22.20 & 0.00 & 52.3 & 0.500 & 0.500 & 19.90 & 0.00 & 49.5 & 80.1\% & 0.500 & 0.500 & 21.05 & 0.00 & 50.9 & 81.5\% & 0.500 \\
Prompt-Ridge & 1,744 & No & \textbf{30.78} & \textbf{22.89} & 60.9 & \textbf{0.922} & 0.500 & 24.17 & 8.40 & \textbf{64.8} & \textbf{93.5\%} & 0.710 & 0.721 & 27.48 & 15.64 & \textbf{62.8} & \textbf{92.6\%} & 0.816 \\
scVI-Latent & 1,744 & Yes & 9.57 & 5.57 & 25.9 & 0.530 & 0.493 & 8.95 & 5.41 & 14.8 & 62.8\% & 0.612 & 0.604 & 9.26 & 5.49 & 20.3 & 60.0\% & 0.571 \\
Arc STATE-Canonical & 1,744 & Yes & 15.71 & 8.00 & 34.0 & 0.670 & 0.557 & 14.34 & 5.93 & 26.4 & 88.2\% & 0.711 & 0.746 & 15.03 & 6.96 & 30.2 & 84.5\% & 0.690 \\
Arc STATE-DEHead & 1,744 & Yes & 26.68 & 18.58 & 55.6 & 0.753 & 0.544 & 21.08 & 6.27 & 42.3 & 90.2\% & 0.762 & 0.756 & 23.88 & 12.42 & 49.0 & 86.5\% & 0.757 \\
chemCPA & 1,744 & Yes & 26.59 & 18.66 & 50.9 & 0.767 & 0.593 & 21.94 & 9.48 & 51.0 & 86.9\% & 0.788 & 0.761 & 24.26 & 14.07 & 51.0 & 83.7\% & 0.777 \\
VCC-MLP & 1,744 & Yes & 23.57 & 16.34 & 42.6 & 0.728 & 0.568 & 22.25 & 11.14 & 50.8 & 83.7\% & 0.767 & 0.755 & 22.91 & 13.74 & 46.7 & 80.2\% & 0.748 \\
BioEmb-Ridge & 1,744 & Yes & 28.99 & 19.21 & 54.2 & 0.860 & 0.588 & 25.15 & 9.82 & 61.2 & 87.8\% & 0.779 & \textbf{0.763} & 27.07 & 14.52 & 57.7 & 86.4\% & 0.819 \\
Arc PIE-PerceiverIO & 1,744 & Yes & 29.29 & 21.11 & 53.1 & 0.825 & 0.546 & \textbf{28.56} & \textbf{19.33} & 59.0 & 83.0\% & \textbf{0.790} & 0.716 & \textbf{28.93} & \textbf{20.22} & 56.1 & 81.9\% & 0.808 \\
\midrule
\rowcolor{RowHighlight} \textbf{CellCodex (Ours)} & 1,744 & \textbf{No} & 30.73 & 21.14 & \textbf{61.8} & 0.910 & \textbf{0.610} & 24.32 & 8.95 & 63.5 & 90.3\% & 0.788 & 0.753 & 27.53 & 15.05 & 62.6 & 89.9\% & \textbf{0.849} \\
\bottomrule
\end{tabular}}
\end{table*}

\begin{figure*}[t]
    \centering
    \includegraphics[width=\textwidth]{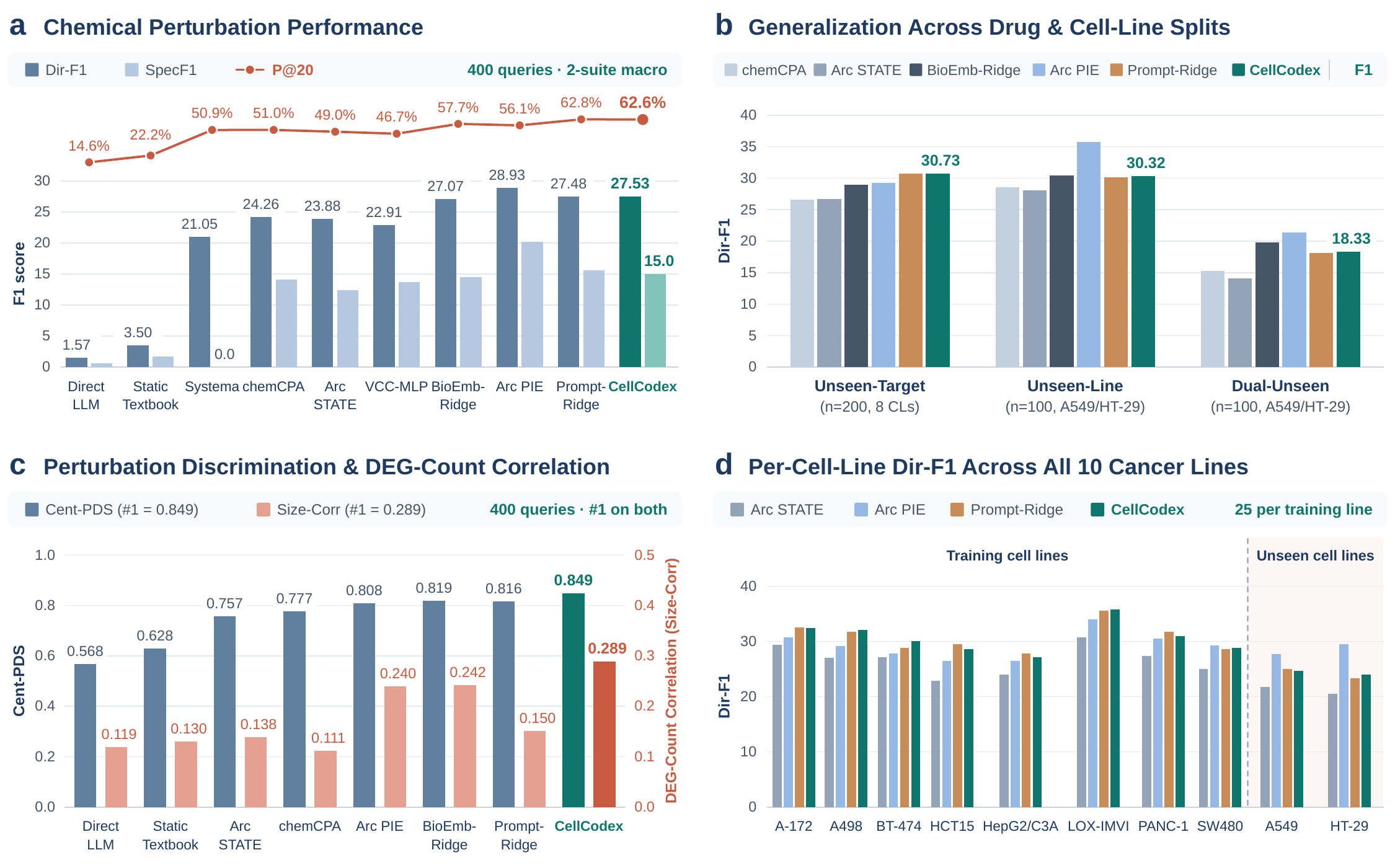}
    \caption{\textbf{Chemical perturbation benchmark across 400 held-out Tahoe-100M drug screens.} \textbf{a}, Two-suite macro performance (Dir-F1, SpecF1, and P@20) across all 400 chemical perturbations. \textbf{b}, Dir-F1 for the three drug generalization quadrants. \textbf{c}, Two-suite macro Cent-PDS and Size-Corr. \textbf{d}, Dir-F1 by cell line for Arc STATE-DEHead, Arc PIE, Prompt-Ridge, and \method. Each training line contributes 25 held-out drug queries.}
    \label{fig:drug400}
\end{figure*}

Across 400 Tahoe-100M drug queries, \method\ reaches 27.53 macro Dir-F1, 17.6 times direct prompting at 1.57, and ranks first in overall perturbation discrimination at 0.849 Cent-PDS and DEG-count correlation at 0.289 Size-Corr, compared with 28.93 Dir-F1 for Arc PIE and 27.48 for Prompt-Ridge (\Cref{tab:main_drug400} and \Cref{fig:drug400}a,c).

\paragraph{Discriminating unseen drugs.}
On the 200 queries spanning 50 held-out compounds in the eight training lines, \method\ achieves 30.73 Dir-F1 and 61.75 P@20, outperforming every neural and bio-embedding baseline in Dir-F1 across seven of eight cancer lines, with Arc PIE leading on SW480 at 29.31 versus 28.86 (\Cref{fig:drug400}d and Appendix \Cref{tab:app_drug400_cl}). Prompt-Ridge attains 30.78 Dir-F1 by emitting a single constant list per training line; its Cent-PDS reaches 0.922 when cell lines are pooled but falls to chance at 0.500 when ranking compounds within each line. Under within-cell-line discrimination, \method\ ranks first at 0.610, ahead of chemCPA at 0.593 and BioEmb-Ridge at 0.588, showing that similar aggregate gene-set overlap can mask substantial differences in compound discrimination within a shared cellular context.

\paragraph{Transfer to held-out cell lines.}
On unprofiled A549 and HT-29 cells, \method\ reaches 24.32 Dir-F1, 63.5 P@20, and 0.753 within-line discrimination, outperforming Arc STATE-DEHead, chemCPA, and VCC-MLP in Dir-F1 and Arc PIE in P@20 at 63.5 versus 59.0. Expression-space models observing measured A549 and HT-29 $\mu_0$ attain higher overlap and rare-gene specificity on these lines: Arc PIE reaches 28.56 Dir-F1 and 19.33 SpecF1 versus 8.95 for \method, and 21.40 versus 18.33 on the 100 Dual-Unseen queries, while BioEmb-Ridge achieves 0.763 in within-line discrimination.

\subsection{Tool-Use Dynamics, Homologous Cell-Line Selection, and System Comparisons}
\label{sec:res_agent}

\begin{figure*}[t]
    \centering
    \includegraphics[width=\textwidth]{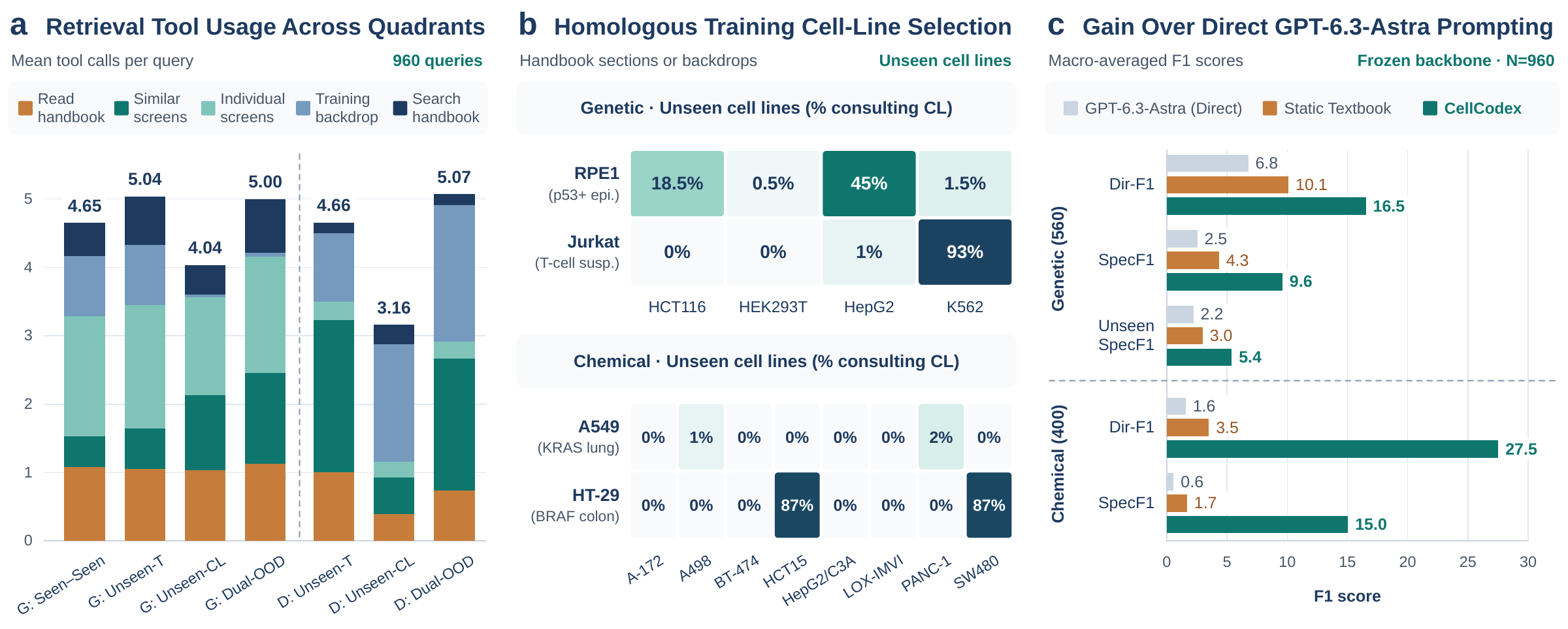}
    \caption{\textbf{Tool-use dynamics, homologous cell-line selection, and system comparisons across all 960 queries.} \textbf{a}, Mean retrieval tool calls per query across generalization quadrants in genetic and chemical benchmarks. \textbf{b}, Fraction of unseen-cell-line queries consulting each training cell line: without observing unseen $\mu_0$, \method\ maps Jurkat to hematopoietic K562 (93\%), RPE1 to p53-competent epithelial HepG2 and HCT116 (45\% and 18.5\%), and colorectal HT-29 to colorectal HCT15 and SW480 (87\% each, 0\% on all six other organs). \textbf{c}, Comparison of three configurations on the same frozen GPT-6.3-Astra backbone across all 960 perturbations.}
    \label{fig:agent_behavior}
\end{figure*}

Analyzing all 960 logged trajectories reveals how \method\ adapts its retrieval strategy to target novelty and how it reasons about unprofiled cell lines (\Cref{fig:agent_behavior}, \Cref{tab:agent_telemetry}, and \Cref{tab:evolution_ablation}).

\begin{table*}[ht!]
\centering
\small
\setlength{\tabcolsep}{4.0pt}
\caption{\textbf{Tool-use statistics across all 960 held-out queries (560 genetic and 400 chemical).} Reports mean calls per query across the five retrieval tools by generalization quadrant, together with mean reasoning rounds and handbook sections read. On unseen targets and drugs lacking cross-line records, CellCodex increases similar-experiment and individual-control queries.}
\label{tab:agent_telemetry}
\resizebox{\textwidth}{!}{%
\begin{tabular}{llrrrrrrr}
\toprule
Modality & Quadrant / Overall & $n$ & Tools/Q & ReadBook & SearchBook & SimilarExp & IndivExp & Backdrop \\
\midrule
Genetic & Seen--Seen & 60 & 4.65 & 1.08 & 0.48 & 0.45 & 1.75 & 0.88 \\
Genetic & Unseen-Target & 100 & 5.04 & 1.05 & 0.71 & 0.59 & 1.81 & 0.88 \\
Genetic & Unseen-Line & 200 & 4.04 & 1.03 & 0.43 & 1.10 & 1.43 & 0.04 \\
Genetic & Dual-Unseen & 200 & 5.00 & 1.13 & 0.79 & 1.33 & 1.70 & 0.05 \\
\rowcolor{RowHighlight} \textbf{Genetic} & \textbf{All (2.96 turns, 3.2 sections/Q)} & \textbf{560} & \textbf{4.62} & 1.08 & 0.61 & 1.02 & 1.63 & 0.28 \\
\midrule
Chemical & Unseen-Target & 200 & 4.66 & 1.00 & 0.15 & 2.23 & 0.27 & 1.01 \\
Chemical & Unseen-Line & 100 & 3.16 & 0.39 & 0.28 & 0.54 & 0.23 & 1.72 \\
Chemical & Dual-Unseen & 100 & 5.07 & 0.74 & 0.16 & 1.93 & 0.24 & 2.00 \\
\rowcolor{RowHighlight} \textbf{Chemical} & \textbf{All (2.78 turns, 1.5 sections/Q)} & \textbf{400} & \textbf{4.38} & 0.79 & 0.18 & 1.73 & 0.25 & 1.44 \\
\bottomrule
\end{tabular}}
\end{table*}

Across both modalities, the model modulates both reasoning depth and tool selection without hardcoded routing rules. Genetic queries average 2.96 rounds and 4.62 lookup calls, increasing both similar-peer and contrastive individual-screen lookups whenever cross-line records of the target are absent (\Cref{fig:agent_behavior}a). Chemical queries adapt even more strongly, averaging 2.78 rounds with 22.0\% submitting early at round 2 and reducing lookup calls from 5.07 on Dual-Unseen drugs to 3.16 in the Unseen-Line quadrant, where cross-line training records are largely available. Across all 960 queries, keyword search is used sparingly to verify specific exceptions rather than to flood context.

When predicting the four unseen cell lines without baseline expression profiles, \method\ consistently retrieves biologically matched training cell lines purely from cellular identity (\Cref{fig:agent_behavior}b). For suspension T-lymphoblasts in Jurkat, it consults hematopoietic suspension K562 in 93\% of queries while ignoring adherent epithelial lines. For p53-competent adherent retinal epithelium in RPE1, it consults p53-competent epithelial HepG2 in 45\% and HCT116 in 18.5\% of queries while consulting p53-null K562 in only 1.5\%. For colorectal adenocarcinoma HT-29, it consults colorectal HCT15 and SW480 in 87\% of queries each and consults all six non-colorectal training lines 0\% of the time. Conversely, for lung adenocarcinoma A549, which lacks a lung analog among the eight training lines, it relies on the Pan-Tahoe backdrop in 100\% of queries while consulting individual training-line sections in at most 2\% of queries.

\begin{table*}[ht!]
\centering
\small
\setlength{\tabcolsep}{3.8pt}
\caption{\textbf{Three configurations of the same frozen backbone (GPT-6.3-Astra) across all 960 held-out perturbations.} Compares direct prompting, a static compiled handbook without database tools, and full CellCodex (Experimental Database, Reference Handbook, and multi-turn tool use) across genetic (560) and chemical (400) benchmarks.}
\label{tab:evolution_ablation}
\resizebox{\textwidth}{!}{%
\begin{tabular}{llccccccc}
\toprule
Modality \& System Variant & Knowledge \& Inference Setup & Dir-F1 & SpecF1 & P@20 & DirAcc & Cent-PDS & Size-Corr & $n_{\text{pred}}$ \\
\midrule
\multicolumn{9}{l}{\textit{Genetic Track: 560-Perturbation Benchmark (3-Suite Macro)}} \\
GPT-6.3-Astra (Direct) & Direct prompting ($N=0$) & 6.76 & 2.54 & 18.22 & 82.2\% & 0.685 & 0.442 & 92.7 \\
Static Textbook & Reflection-compiled handbook only ($N=240$) & 10.10 & 4.33 & 23.13 & 88.1\% & 0.736 & 0.529 & 160.6 \\
\rowcolor{RowHighlight} \textbf{CellCodex (Ours)} & \textbf{Database + 45-section Handbook + tools ($N=1{,}849$)} & \textbf{16.53} & \textbf{9.60} & \textbf{34.13} & \textbf{92.9\%} & \textbf{0.794} & \textbf{0.547} & 255.3 \\
\multicolumn{9}{l}{\footnotesize\color{SlateGray} Genetic 4-quadrant Dir-F1 (Direct $\rightarrow$ Static Textbook $\rightarrow$ CellCodex): Seen--Seen 8.3 $\rightarrow$ 11.5 $\rightarrow$ \textbf{23.5}; Unseen-Target 3.6 $\rightarrow$ 3.6 $\rightarrow$ \textbf{7.8}; Unseen-Line 8.3 $\rightarrow$ 14.7 $\rightarrow$ \textbf{23.9}; Dual-Unseen 6.6 $\rightarrow$ 9.1 $\rightarrow$ \textbf{12.1}.} \\
\midrule
\multicolumn{9}{l}{\textit{Chemical Track: 400-Perturbation Tahoe-100M Benchmark (2-Suite Macro)}} \\
GPT-6.3-Astra (Direct) & Direct prompting ($N=0$) & 1.57 & 0.57 & 14.61 & 58.3\% & 0.568 & 0.119 & 67.7 \\
Static Textbook & Reflection-compiled pharmacology handbook ($N=160$) & 3.50 & 1.68 & 22.24 & 70.7\% & 0.628 & 0.130 & 103.5 \\
\rowcolor{RowHighlight} \textbf{CellCodex (Ours)} & \textbf{CL-centered Database + 41-section Handbook + tools ($N=1{,}744$)} & \textbf{27.53} & \textbf{15.05} & \textbf{62.61} & \textbf{89.9\%} & \textbf{0.849} & \textbf{0.289} & 865.9 \\
\multicolumn{9}{l}{\footnotesize\color{SlateGray} Chemical 3-quadrant Dir-F1 (Direct $\rightarrow$ Static Textbook $\rightarrow$ CellCodex): Unseen-Target 1.7 $\rightarrow$ 4.0 $\rightarrow$ \textbf{30.7}; Unseen-Line 1.5 $\rightarrow$ 3.1 $\rightarrow$ \textbf{30.3}; Dual-Unseen 1.4 $\rightarrow$ 2.8 $\rightarrow$ \textbf{18.3}.} \\
\bottomrule
\end{tabular}}
\end{table*}

\Cref{tab:evolution_ablation} and \Cref{fig:agent_behavior}c compare three configurations of frozen GPT-6.3-Astra across all 960 perturbations. Moving from direct prompting to the Stage-1 reflection-compiled handbook raises Dir-F1 from 6.76 to 10.10 on genetics and from 1.57 to 3.50 on drugs. Combining the full training database, expanded hierarchical handbook, and multi-turn tool use further elevates Dir-F1 to 16.53 on genetics and 27.53 on drugs. On Tahoe-100M, expanding mean prediction length from 103.5 to 865.9 genes is accompanied by large increases in ranking precision, sign accuracy, and discrimination, with P@20 rising from 22.2 to 62.6, DirAcc from 70.7\% to 89.9\%, and Cent-PDS from 0.628 to 0.849, reflecting improved mechanistic recovery alongside response-size calibration.

\enlargethispage{1.2\baselineskip}
\subsection{Qualitative Reasoning Trajectories}
\label{sec:res_cases}

Inspecting logged trajectories illustrates how handbook reading, peer aggregation, and contrastive single-screen inspection work together across focal, broad, and pharmacological unseen perturbations.

\begin{casebox}{Representative Multi-Turn Reasoning Trajectories on Unseen Perturbations}
\small
\textbf{Focal unseen target: \texttt{CAND1} in HCT116 (23 true DEGs).}
In round 1, \method\ opens the ubiquitin, HCT116, and X-Atlas handbook sections, aggregates COP9 signalosome peers (\texttt{COPS2}--\texttt{6,8}, \texttt{GPS1}), and individually inspects \texttt{CUL1}, \texttt{SKP1}, \texttt{CUL2}, and \texttt{DCUN1D5} to separate cullin-exchange regulation from single-cullin loss. Identifying \texttt{CAND1}'s role in \texttt{CUL3}--\texttt{KEAP1} cycling, round 2 inspects \texttt{KEAP1}, \texttt{UBA3}, \texttt{NAE1}, and \texttt{NEDD8} alongside the HCT116 backdrop to isolate NRF2 derepression. Submitting 18 genes, it recovers rare antioxidant effectors including \texttt{OSGIN1+}, \texttt{GCLM+}, \texttt{SRXN1+}, \texttt{GCLC+}, and \texttt{MT1E$-$}, reaching 53.7 Dir-F1 and 48.0 SpecF1, compared with Dir-F1 scores of 0.7 for Arc PIE and 2.5 for TxPert.

\vspace{0.35em}
\textbf{Dual-unseen focal ER glycosylation: \texttt{TMEM258} in unseen Jurkat (23 true DEGs).}
Round 1 uses K562 as a reference, reads the glycosylation, ER, and Replogle sections, pools peers (\texttt{DAD1}, \texttt{DDOST}, \texttt{ALG2}, \texttt{DHDDS}, \texttt{NUS1}, \texttt{GMPPB}, \texttt{ALG13}), and checks \texttt{DAD1} and \texttt{DDOST} individually. Round 2 cross-checks ER chaperones (\texttt{HSP90B1}, \texttt{CALR}, \texttt{PDIA6}, \texttt{HYOU1}) for transfer to Jurkat. The 21 predictions include \texttt{DNAJB11+}, \texttt{HYOU1+}, \texttt{PPIB+}, and \texttt{CANX+}, reaching 63.6 Dir-F1 and 70.0 P@20 compared with 18.9 Dir-F1 for Arc PIE.

\vspace{0.35em}
\textbf{Dual-unseen broad cascades: \texttt{KPNB1} and \texttt{RPL5} in unseen RPE1 (1,866 and 1,810 true DEGs).}
For Importin-$\beta$1 (\texttt{KPNB1}), round 1 maps RPE1 to p53-competent HepG2, reads nuclear transport and mitosis sections, queries karyopherin peers, and inspects Ran-cycle regulators individually; round 2 checks nucleoporins before outputting 1,169 genes for 42.1 Dir-F1 and 95.0 P@20. For \texttt{RPL5}, round 1 reads 60S ribosomal sections and searches \texttt{5S RNP}, and round 2 inspects \texttt{GTF3A} and \texttt{RPF2} to distinguish 5S RNP p53 attenuation from canonical 60S collapse, outputting 1,969 genes for 51.0 Dir-F1 and 95.0 P@20.

\vspace{0.35em}
\textbf{Small-molecule pharmacology: \texttt{Brimonidine} in A-172 and \texttt{Bimiralisib} in unseen A549.}
For unseen $\alpha_2$-adrenergic agonist \texttt{Brimonidine} at $0.5~\mu\text{M}$ in A-172, round 1 retrieves the A-172 backdrop and selects training $\alpha_2$ agonists \texttt{Clonidine} and \texttt{Dexmedetomidine}, submitting 1,238 genes at round 2 for 40.0 Dir-F1. For dual-unseen PI3K/mTOR inhibitor \texttt{Bimiralisib} in held-out A549, round 1 aggregates PI3K/mTOR peers (\texttt{GSK1059615}, \texttt{Sapanisertib}, \texttt{AZD-8055}, \texttt{Alpelisib}) and round 2 inspects individual drug records across KRAS-mutant training lines \texttt{PANC-1}, \texttt{HCT15}, and \texttt{SW480} to reflect A549's KRAS-mutant background, outputting 972 genes for 32.0 Dir-F1, with BioEmb-Ridge at 34.0, Arc PIE at 9.2, and Arc STATE-DEHead at 5.6.
\end{casebox}

\section{Discussion}
\label{sec:discussion}

\method\ shows that a frozen frontier LLM equipped with reflection-distilled biological knowledge and interactive access to a quantitative experimental database can serve as an accurate, training-free virtual cell across genetic and chemical perturbations. Across 560 held-out CRISPRi knockdowns, it leads all twelve reported metrics over direct prompting and nine task-specific baselines; on 400 Tahoe-100M drug screens, it raises Dir-F1 17.6-fold over direct prompting, ranks first in overall perturbation discrimination, within-cell-line unseen-drug discrimination, and response-size correlation, and outperforms all neural and bio-embedding baselines on seven of eight training cancer lines. The chemical benchmark also clarifies why within-line discrimination must accompany aggregate overlap: memorizing a cell line's shared response recovers common DEGs, whereas distinguishing compounds requires predicting how each drug departs from that baseline program.

Two complementary mechanisms account for these capabilities. Offline iterative prediction--error reflection converts training mistakes into explicit mechanistic rules and cross-cell-line sign reversals organized inside a modular handbook, while the Experimental Database preserves full-genome quantitative records, source-line-centered pharmacological excess, and dose alignment. Online, bounded multi-turn tool use lets the frozen LLM combine handbook reasoning, peer consensus, contrastive individual screens, and homologous training cell lines into auditable trajectories that calibrate response breadth from focal lesions to broad cascades.

The held-out drug lines also delineate the role of measured baseline expression. On A549 and HT-29, expression-space models that observe untreated $\mu_0$, led by Arc PIE, attain higher overall Dir-F1 and rare-gene specificity than \method. Knowing which lineage-specific transcripts are abundant before treatment directly informs which genes can be downregulated under drug stress, making optional baseline-profile conditioning a direct extension whenever unperturbed measurements are available.

Finally, current predictions target ranked directional gene sets rather than continuous single-cell distributions. Extending this training-free database and reflection framework to combinatorial perturbations, multi-timepoint dynamics, and trajectory-level uncertainty for experimental design represents a natural progression as new perturbation atlases accumulate without requiring model retraining.

{\footnotesize\linespread{0.95}\selectfont
\setlength{\bibsep}{0.2pt plus 0.1pt}

}

\clearpage
\appendix

\section{Benchmark Partitions and Reference Handbook Structure}
\label{app:splits}

\Cref{tab:app_splits} summarizes the benchmark partitions across all 960 held-out test perturbations, and \Cref{tab:app_handbook} reports the structure and word counts of both compiled Reference Handbooks.

\paragraph{Preprocessing.}
Across all datasets, we retain protein-coding genes with adjusted $P<0.05$, mean expression of at least 0.25 counts per 10,000 in either group, and $|\log_2\mathrm{FC}|$ of at least 0.35 for CRISPRi or 0.50 for drugs, requiring at least 50 perturbed cells and at least 10 non-target DEGs for CRISPRi or 15 DEGs for drugs. For multi-dose chemical screens, one representative active dose is retained per compound--cell-line pair; exact filtering scripts are released with the code.

\begin{table*}[ht!]
\centering
\small
\setlength{\tabcolsep}{4.5pt}
\caption{\textbf{Benchmark dataset partitions across genetic and chemical modalities (960 held-out test perturbations).} Genetic screens combine Replogle--Nadig and X-Atlas/Orion CRISPRi datasets across six human cell lines; chemical screens come from Tahoe-100M across ten cancer cell lines. CellCodex uses training data only and does not use baseline expression profiles for the four unseen test cell lines (RPE1, Jurkat, A549, HT-29).}
\label{tab:app_splits}
\resizebox{\textwidth}{!}{%
\begin{tabular}{llrrrl}
\toprule
Modality & Partition & Cell Lines & Perturbations & Targets/Drugs & Evaluation Quadrants \\
\midrule
Genetic (CRISPRi) & Training & HCT116, HEK293T, K562, HepG2 & 1,849 & 1,399 & Database \& reference handbook source \\
Genetic (CRISPRi) & Validation & HCT116 & 120 & 120 & 40 Seen--Seen, 80 Unseen-Target (baseline tuning) \\
Genetic (CRISPRi) & HCT116-Test & HCT116 & 160 & 160 & 60 Seen--Seen, 100 Unseen-Target \\
Genetic (CRISPRi) & RPE1-OOD & RPE1 (unseen) & 200 & 200 & 100 Unseen-Line, 100 Dual-Unseen \\
Genetic (CRISPRi) & Jurkat-OOD & Jurkat (unseen) & 200 & 200 & 100 Unseen-Line, 100 Dual-Unseen \\
\midrule
Chemical (Tahoe-100M) & Training & 8 cancer lines & 1,744 & 218 & Database \& reference handbook source \\
Chemical (Tahoe-100M) & Validation & 8 cancer lines & 192 & 24 & Held-out compounds (baseline tuning) \\
Chemical (Tahoe-100M) & Held-out drugs & 8 cancer lines & 200 & 50 & 200 Unseen-Target (25 per training line) \\
Chemical (Tahoe-100M) & Held-out lines & A549, HT-29 (unseen) & 200 & 139 & 100 Unseen-Line (51/49), 100 Dual-Unseen (50/50) \\
\bottomrule
\end{tabular}}
\end{table*}

\begin{table*}[ht!]
\centering
\small
\setlength{\tabcolsep}{4.5pt}
\caption{\textbf{Structure of the compiled genetic and chemical Reference Handbooks.} Both handbooks are compiled offline from training screens alone via iterative prediction--error reflection and full-corpus expansion, and contain zero mentions of the held-out test cell lines.}
\label{tab:app_handbook}
\resizebox{\textwidth}{!}{%
\begin{tabular}{llrrrl}
\toprule
Modality & Volume & Sections & Words & Mean (Range) & Contents \\
\midrule
Genetic & Core Volume & 1 & 6,774 & 6,774 & 10 canonical gene modules, scale calibration, cross-line reasoning \\
Genetic & Vol I: Assay Platforms & 2 & 3,988 & 1,994 (1,852--2,136) & X-Atlas/Orion, Replogle--Nadig \\
Genetic & Vol II: Training Cell Lines & 4 & 10,613 & 2,653 (2,183--3,653) & HCT116, HEK293T, HepG2, K562 \\
Genetic & Vol III: Mechanisms & 39 & 99,299 & 2,546 (1,417--3,981) & 39 molecular-machinery sections (83 discoveries, 35 cross-line reversals) \\
\rowcolor{RowHighlight} \textbf{Genetic Total} & \textbf{Reference Handbook} & \textbf{45+1} & \textbf{120,674} & -- & \textbf{Unseen-CL mentions = 0 (RPE1 / Jurkat)} \\
\midrule
Chemical & Core Volume & 1 & 6,665 & 6,665 & 25 pharmacological modules, 2.24x dose concordance, lineage-program suppression \\
Chemical & Vol I: Assay Platform & 1 & 6,341 & 6,341 & Tahoe-100M (1,744 screens, 218 drugs) \\
Chemical & Vol II: Training Cell Lines & 8 & 23,682 & 2,960 (2,217--3,789) & A-172, A498, BT-474, HCT15, HepG2/C3A, LOX-IMVI, PANC-1, SW480 \\
Chemical & Vol III: Pharmacology & 32 & 74,279 & 2,321 (1,567--3,368) & 32 pharmacological sections (75 centered signatures, 25 line divergences) \\
\rowcolor{RowHighlight} \textbf{Chemical Total} & \textbf{Reference Handbook} & \textbf{41+1} & \textbf{110,967} & -- & \textbf{Unseen-CL mentions = 0 (A549 / HT-29)} \\
\bottomrule
\end{tabular}}
\end{table*}

\clearpage
\section{Per-Suite and Per-Cell-Line Breakdowns}
\label{app:breakdowns}

\Cref{tab:app_gene560_suites} reports per-suite performance across HCT116-Test, RPE1-OOD, and Jurkat-OOD on the 560-perturbation genetic benchmark. \Cref{tab:app_drug400_cl} reports per-cell-line Dir-F1 and P@20 across all ten Tahoe-100M cancer cell lines.

{\renewcommand{\arraystretch}{0.87}
\begin{table*}[ht!]
\centering
\small
\setlength{\tabcolsep}{3.5pt}
\caption{\textbf{Per-suite breakdown of the complete 560-perturbation formal genetic benchmark.} Reports Dir-F1, SpecF1, P@20, and Cent-PDS separately for HCT116-Test (160), RPE1-OOD (200), and Jurkat-OOD (200). Best values among full-data models are in bold.}
\label{tab:app_gene560_suites}
\resizebox{\textwidth}{!}{%
\begin{tabular}{l|cccc|cccc|cccc}
\toprule
& \multicolumn{4}{c|}{HCT116-Test (160)} & \multicolumn{4}{c|}{RPE1-OOD (200)} & \multicolumn{4}{c}{Jurkat-OOD (200)} \\
Model & F1 & Spec & P@20 & PDS & F1 & Spec & P@20 & PDS & F1 & Spec & P@20 & PDS \\
\midrule
GPT-6.3-Astra (Direct) & 5.34 & 3.33 & 11.7 & 0.710 & 9.85 & 2.01 & 33.2 & 0.710 & 5.09 & 2.27 & 9.8 & 0.635 \\
Static Textbook & 6.54 & 4.12 & 14.7 & 0.714 & 15.28 & 4.13 & 38.8 & 0.735 & 8.49 & 4.75 & 15.9 & 0.758 \\
\midrule
Systema-Mean (Full) & 5.45 & 0.00 & 8.6 & 0.495 & 19.00 & 0.00 & 41.2 & 0.492 & 8.07 & 0.00 & 12.1 & 0.494 \\
Prompt-Ridge (Full) & 8.02 & 5.66 & 15.8 & 0.655 & 23.48 & 6.98 & 44.4 & 0.648 & 10.50 & 5.60 & 16.3 & 0.702 \\
scVI-Latent (Full) & 4.36 & 3.29 & 11.8 & 0.568 & 14.66 & 8.57 & 18.9 & 0.550 & 5.63 & 3.27 & 9.3 & 0.557 \\
Arc STATE-DEHead (Full) & 8.33 & 6.69 & 16.4 & 0.689 & 18.04 & 9.19 & 33.2 & 0.654 & 12.01 & 7.47 & 18.9 & 0.722 \\
VCC-MLP (Full) & 8.67 & 6.33 & 16.7 & 0.705 & 17.38 & 9.73 & 35.6 & 0.673 & 12.04 & 7.79 & 20.4 & 0.778 \\
TxPert-KG-GAT (Full) & 9.30 & 7.21 & 16.1 & 0.711 & 19.05 & 10.37 & 36.4 & 0.653 & 12.93 & 8.38 & 19.9 & 0.778 \\
Arc PIE-PerceiverIO (Full) & 8.13 & 6.57 & 19.4 & 0.653 & 22.21 & \textbf{12.13} & 43.7 & 0.663 & 11.31 & 7.48 & 25.0 & 0.693 \\
BioEmb-Ridge (Full) & 6.30 & 3.49 & 18.4 & 0.685 & \textbf{23.63} & 8.77 & 44.1 & 0.682 & 12.24 & 7.05 & 23.4 & 0.740 \\
\midrule
\rowcolor{RowHighlight} \textbf{CellCodex (Ours)} & \textbf{13.66} & \textbf{9.84} & \textbf{25.3} & \textbf{0.768} & 20.89 & 9.62 & \textbf{48.3} & \textbf{0.787} & \textbf{15.04} & \textbf{9.35} & \textbf{28.8} & \textbf{0.826} \\
\bottomrule
\end{tabular}}
\end{table*}

\vspace{-1.0em}
\begin{table*}[ht!]
\centering
\small
\setlength{\tabcolsep}{4.0pt}
\caption{\textbf{Per-cell-line breakdown across all ten Tahoe-100M cancer cell lines (Dir-F1 / P@20).} Each training line has 25 queries on held-out compounds; A549 (101) and HT-29 (99) are held-out cell lines. $^\dagger$Prompt-Ridge emits one constant list per training cell line on held-out drugs (W-PDS = 0.500). Bold marks the highest Dir-F1 and P@20 among drug-conditioned models in each row.}
\label{tab:app_drug400_cl}
\resizebox{\textwidth}{!}{%
\begin{tabular}{ll|c|ccccc}
\toprule
Cell Line & Setting & Prompt-Ridge$^\dagger$ & STATE-DEHead & chemCPA & BioEmb-Ridge & Arc PIE & \textbf{CellCodex} \\
\midrule
A-172 & Held-out drug (25) & 32.6 / 63 & 29.3 / 62 & 27.4 / 57 & 31.5 / 59 & 30.8 / 56 & \textbf{32.4} / \textbf{66} \\
A498 & Held-out drug (25) & 31.7 / 61 & 27.0 / 55 & 28.1 / 49 & 30.6 / 54 & 29.1 / 53 & \textbf{32.1} / \textbf{59} \\
BT-474 & Held-out drug (25) & 28.8 / 56 & 27.2 / 51 & 25.6 / 46 & 27.4 / 47 & 27.8 / 47 & \textbf{30.1} / \textbf{64} \\
HCT15 & Held-out drug (25) & 29.5 / 65 & 22.9 / 53 & 22.3 / 44 & 25.0 / 54 & 26.5 / 53 & \textbf{28.6} / \textbf{61} \\
HepG2/C3A & Held-out drug (25) & 27.8 / 56 & 24.0 / 56 & 24.7 / 54 & 25.1 / 46 & 26.5 / 46 & \textbf{27.1} / \textbf{59} \\
LOX-IMVI & Held-out drug (25) & 35.5 / 68 & 30.8 / 60 & 31.2 / 54 & 33.6 / 57 & 33.9 / 58 & \textbf{35.8} / \textbf{64} \\
PANC-1 & Held-out drug (25) & 31.7 / 60 & 27.3 / 60 & 26.4 / 56 & 30.2 / 62 & 30.4 / 59 & \textbf{30.9} / \textbf{63} \\
SW480 & Held-out drug (25) & 28.6 / 58 & 25.0 / 48 & 27.1 / 48 & 28.5 / 55 & \textbf{29.3} / 54 & 28.9 / \textbf{57} \\
\midrule
\rowcolor{RowHighlight} A549 & Unseen CL (101) & 25.0 / 64 & 21.7 / 43 & 22.5 / 50 & 25.8 / 61 & \textbf{27.7} / 59 & 24.6 / \textbf{62} \\
\rowcolor{RowHighlight} HT-29 & Unseen CL (99) & 23.3 / 66 & 20.5 / 41 & 21.3 / 52 & 24.4 / 61 & \textbf{29.5} / 59 & 24.0 / \textbf{65} \\
\bottomrule
\end{tabular}}
\end{table*}

}

\vspace{-0.8em}
\section{Implementation Details}
\label{app:impl}

All \method\ evaluations run on frozen GPT-6.3-Astra with parallel tool calling and at most three tool-use rounds per query, with the system prompt providing the Core Volume, Handbook Table of Contents, and training perturbation index. All benchmark splits, baseline protocols, and preprocessing configurations match Section~\ref{sec:setup}. Complete source code, compiled Reference Handbooks, compact training databases, all 960 predictions and reasoning trajectories, and paper reproduction scripts are publicly available at \url{https://github.com/Ori-Replication/cellcodex}.

\end{document}